\documentclass[a4paper,11pt]{article}
\pdfoutput=1
\usepackage{jheppub}
\usepackage{amssymb,amsmath,mathrsfs,enumerate}
\usepackage{graphicx,rotate,multicol}
\usepackage{float}
\usepackage{tikz} 
\usetikzlibrary{angles,quotes,decorations.markings,arrows.meta}
\usepackage{subfig}

\usepackage{slashed}
\usepackage{mathtools}
\usepackage{multirow}
\usepackage{orcidlink}

\allowdisplaybreaks

\title{Echoes from a dying star: tomography of stellar remnants}

\author{Biswarup Das$^{\orcidlink{0009-0000-8486-8795}}$,}
\author{Ujjal Kumar Dey$^{\orcidlink{0000-0002-9620-7561}}$,}
\author{Anna John$^{\orcidlink{0009-0003-1871-3519}}$}
\affiliation{Department of Physical Sciences, Indian Institute of Science Education and Research Berhampur,\\ Ganjam, Odisha 760003, India}

\emailAdd{biswarupd21@iiserbpr.ac.in}
\emailAdd{ujjal@iiserbpr.ac.in}
\emailAdd{anna23@iiserbpr.ac.in}

\abstract{
Supernovae, in general, are excellent sources of neutrinos, but a failed one disrupts the neutrino production due to the formation of black holes. Some of the neutrinos created before black hole formation scatter off the nuclei in the accreting matter surrounding the proto-neutron star and arrive at the detectors at a time after black hole creation and these are called neutrino echoes. A spread in these neutrino echo arrival times could arise both due to scattering through different angles or through different scattering radii, leading to a degeneracy between these two contributions. We investigate the degeneracy between this radial and angular broadening contributions to the echo arrival times and thus trace back the radial structure of the matter surrounding the core before it collapses into a black hole. Our results demonstrate that the temporal distribution of neutrino echoes can provide information on the radial extent of accreting matter and we see that the reconstruction improves as the number of detected neutrino events increases. 
}

\begin{document}
\maketitle
\flushbottom

\section{Introduction}
\label{sec:intro}
Core-collapse supernovae (CCSNe) are widely studied extreme energy astrophysical events that play an important role in multi-messenger astronomical studies. Almost $99\%$ of the total gravitational binding energy of the progenitor star ($\sim 10^{53}~\rm{erg}$) is carried away by neutrinos during such an event, giving rise to almost $10^{58}$ neutrinos with energies $\mathcal{O}(10)$ MeV. A usual CCSN event can be broken down into 3 distinct post core bounce phases. During the first phase, the shock travels through the in-falling matter, disintegrating heavier elements into free proton and electron, leading to a huge burst of $\nu_e$ due to electron capture onto the protons, before it stalls. This is known as the neutronization burst phase, which happens for about $40$ ms post bounce time scale. The next phase is the accretion phase, which goes for about $40~\rm{ms}$ - $1~\rm{s}$. During this period, the neutrinos from the neutrinosphere diffuse out and re-energize the stalled shock \cite{Bethe:1985sox,Janka:1996tu,Burrows:2020qrp,Bollig:2020phc,Boccioli:2025uca,Maltsev:2025bgs}, leading to a successful supernova (SN) explosion, leaving behind the proto-neutron star (PNS). Over the next $10$ s, the neutrinos cool the supernova, which is the cooling phase. However, there is a significant fraction of about $18\%-42\%$ \cite{Neustadt:2021jjt} of these CCSNe events which do not undergo some of the above mentioned phases, and do not lead to a successful SN explosion. Unlike a successful SN, such an event lacks efficient shock revival mechanism, which is essential for the explosion. Hence, in such cases the dense PNS core undergoes further collapse due to substantial fall back of matter on it, leading to the formation of a black hole (BH) \cite{Chan:2017tdg,Sumiyoshi:2006id,Sumiyoshi:2007pp,Sumiyoshi:2008zw,Fischer:2008rh,OConnor:2010moj,daSilvaSchneider:2020ddu,Burrows:2024wqv,Maltsev:2026woo}. These events are called \textit{failed supernovae} \cite{bodenheimer_woosley_1983,Woosley:1993wj,MacFadyen:1998vz,Sumiyoshi:2007pp,Fischer:2008rh,Kochanek:2008mp,OConnor:2010moj,Janka:2012wk,Gerke_2015}. Once the BH is formed, there is a sudden stoppage of neutrino production.
An interesting signature from such failed supernovae is a neutrino echo \cite{Gullin:2021hfv,Beacom:2000qy}. These echoes are neutrinos which are produced before black hole formation, which due to scattering from the nuclei around the PNS, give rise to a delayed neutrino component. Scattering of neutrinos from nuclei occurs even in a usual CCSN but there the delayed neutrino component overlaps with the neutrinos emitted during the cooling phase. In the case of a failed supernova the delayed component can be temporally separated since the neutrino emission abruptly stops at BH formation \cite{Baumgarte:1996iu, Beacom:2000qy,Li:2020ujl}. 
The time delay of the neutrinos depends both on the scattering radii and scattering angles. Even a thin scattering shell with no radial distribution could lead to a distribution of delayed arrival times of the neutrinos due to the difference in scattering angle. A radially extended shell creates additional broadening due to distribution of scattering radii. These different scenarios can give rise to identical mean arrival times. In this work we propose a method to break this degeneracy which would thus help us have more information about the radial structure of the scattering matter. Since higher moments of arrival time could give more information to distinguish these scenarios, we introduce a dimensionless observable which is a ratio of these moments. We thus try to statistically differentiate between angular and radial broadening and thus obtain the fractional and absolute radial spread of the scattering surface surrounding the PNS. There are studies on the properties of the accreting matter surrounding the PNS in failed SN which are performed using hydrodynamical simulations \cite{Sumiyoshi:2007pp,Sumiyoshi:2008zw,Fischer:2008rh,OConnor:2010moj,daSilvaSchneider:2020ddu,Gullin:2021hfv,Pan:2017tpk,Kuroda:2018gqq,Walk:2019miz,Pan:2020idl,Rahman:2021dvs,Kuroda:2023mzi,Halevi:2025mga}. These depend on the progenitor structure, equation of state and hydrodynamic effects. An independent  probe of the distribution of the accreting matter could therefore be a test of these  predictions through simulations. This could play a role in understanding the extent of revival of the shockwave and other properties of a failed SN.
The article is organized as follows. In Sec.~\ref{sec:echo} we discuss the geometrical time delay of the neutrinos, the two scenarios of thin and extended shells in detail and finally introduce the observable. In Sec.~\ref{sec:results} we explain our methodology and show our results. Finally we conclude in Sec.~\ref{sec:conclusion}.

\section{Neutrino echoes from a failed Supernova}
\label{sec:echo}
Supernovae are excellent neutrino factories owing to the underlying processes of electron or positron capture by nucleons, electron-positron annihilation, and nucleon-nucleon bremsstrahlung. Even in a failed supernova, neutrinos are produced before the ultimate fate of BH formation. 
For simplifying our calculations we consider a constant neutrino emission rate and an instantaneous termination of emission. In this regard, it is important to distinguish between three relevant time variables involved in this work. We denote the neutrino emission time by $t_{\rm em}\leq0$ relative to the termination of the primary emission. The additional propagation time of a neutrino due to scattering is denoted by $\tau$. Finally, $t$ is the neutrino echo arrival time at the detector. A neutrino contributes to the echo provided that $t>0$.
The fraction of neutrinos contributing to the echo undergo a coherent elastic neutrino nucleus scattering with the nuclei present in the accreting matter surrounding the PNS. The differential cross section for this process in the lab frame is given by \cite{Freedman:1973yd,Drukier:1984vhf,Horowitz:2003cz,Burrows:2004vq,Biassoni_2012,Papoulias:2013gha,Gullin:2021hfv},
\begin{equation}
\label{eq:diffcrosssec}
\frac{d\sigma}{d\cos\theta}=\frac{G_F^2Q_W^2E_\nu^2}{8\pi}
(1+\cos\theta)F^2(q^2).
\end{equation}
Here $G_F$ is the Fermi coupling constant, $Q_W$ is the weak nuclear charge, $E_{\nu}$ corresponds to neutrino energy and $F(q)$ is the nuclear form factor. The scattering angle is $\theta$ and throughout the paper we use the substitution $1+ \cos \theta=1+\mu$ for convenience. The radial density profile used in this work is $\rho(r)=\rho_0
\left(\frac{r}{r_0}\right)^{-3/2}
e^{-r/r_1}$ \cite{Gullin:2021hfv}, where $r_0$ is the reference radius which normalizes the power law density profile and $r_1$ is the scale governing the exponential suppression of density.

\subsection{Geometrical Time Delay}
\label{subsec: delay}
It is important to understand the geometrical time delay undergone by the neutrinos scattered off the nuclei. In the  diagram below we  illustrates the geometry of the scattering.
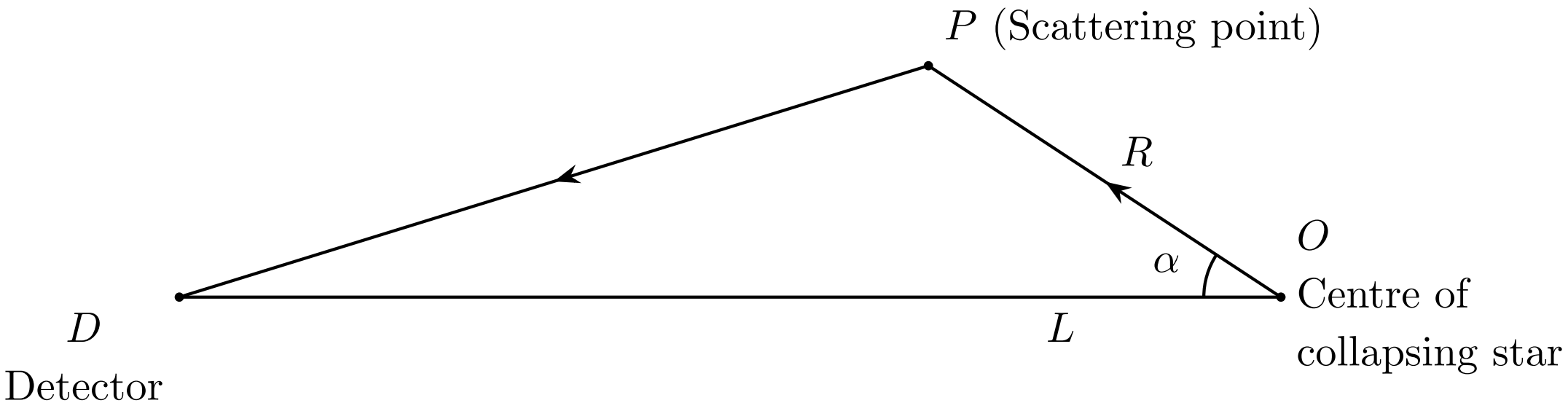
\begin{figure}[htbp]
    \centering
\begin{tikzpicture}[line width=0.8pt]
    \coordinate (D) at (0,0);
    \coordinate (O) at (10,0);
    \coordinate (P) at (6.8,2.1);

\draw (O) -- (D) node[pos=0.2,below] {$L$};

\draw[postaction={decorate},
      decoration={markings,
        mark=at position 0.5 with {\arrow{Stealth}}}]
    (O) -- (P) node[midway,above right] {$R$};

\draw[postaction={decorate},
      decoration={markings,
        mark=at position 0.5 with {\arrow{Stealth}}}]
    (P) -- (D);

    \pic[draw, angle radius=7mm, angle eccentricity=1.55,
         "$\alpha$"] {angle=P--O--D};

    \fill (D) circle (1.2pt)
        node[below left,align=center] {$D$\\Detector};
    \fill (P) circle (1.2pt)
        node[above right] {$P$ (Scattering point)};
    \fill (O) circle (1.2pt)
        node[right,align=left] {$O$\\Centre of \\ collapsing star};
\end{tikzpicture}
\caption{Geometry of scattering.}
\label{fig:scattering}
\end{figure}
From Fig.~\ref{fig:scattering}, OP $= R$ is the distance of the scattering point from the centre of the collapsing star, and OD $= L$ is the distance from the centre of star to the detector on earth. Using the law of cosines, PD $= \sqrt{L^2 + R^2 - 2LR\cos\alpha}$. Thus, the total geometric path travelled by a neutrino that has undergone scattering from the nuclei is,
\begin{equation}
\label{eq:geodis}
    d_{\mathrm{geom}}
    = R + \sqrt{L^2 + R^2 - 2LR\cos\alpha}.
\end{equation}
From this, we can compute the additional travel time of the neutrinos $\tau =\left(d_{\mathrm{geom}}-L \right)/c$. Simplifying through approximations using $L \gg R$ and the fact that $\alpha\simeq\theta$, where $\theta$ is the scattering angle, we get,
\begin{align}
\label{eq:geotime}
    \tau
    &= \frac{R}{c}(1-\cos\theta).
\end{align}
Thus, the range for the geometric delay would be $0\leq\tau\leq 2R/c.$ It is to be noted that this corresponds to the extra time taken by the neutrino due to scattering and is different from the neutrino emission time and the observed arrival time of neutrinos at the detector.  
We consider two scenarios of neutrino scattering happening either from a fixed radius or from a thick shell. A thick shell could be seen as a superposition of infinitely many thin shells. While scattering at a fixed radius introduces temporal broadening through the distribution of scattering angles, an extended scattering region introduces an additional contribution arising from the distribution of scattering radii. Even though we know that the realistic scenario is of a thick shell and not a thin shell, distinguishing between these scenarios and understanding their individual contributions would allow us to investigate the radial distribution of the scattering matter. In order to understand this better we examine these two cases separately in the coming sections.

\subsection{Case 1: Thin shell}
\label{subsec:thin}
In this section we discuss the contribution to the late neutrino arrival time from angular broadening alone. Here we consider that the neutrino scattering is taking place at a fixed scattering radius, say $R_s$ and that there is no radial extension to the scattering shell. We refer to this scenario as the thin shell scattering. 
From Eq.~\eqref{eq:diffcrosssec} we know that the differential cross section is proportional to the nuclear form factor and its approximate form is given as \cite{Burrows:2002jv,Burrows:2004vq,Shima:2025ayj},
\begin{equation}
\label{eq:ff}
    F^2(q)=e^{-y(1-\mu)},
\end{equation}
where $y\simeq
\left(\frac{E_\nu}{56\,\mathrm{MeV}}\right)^2
\left(\frac{A}{100}\right)^{2/3}$. Using this we obtain the expression for the normalized probability distribution for the scattering angle as, 
\begin{equation}
\label{eq:angleprob}
    p(\mu)=
\frac{(1+\mu)e^{-y(1-\mu)}}
{\displaystyle\int_{-1}^{1}
(1+\mu^{\prime})e^{-y(1-\mu^{\prime})}d\mu^{\prime}}.
\end{equation}
Using this angular probability distribution we could calculate the probability that the neutrino scatters within the  angular interval $\mu$ and $(\mu + d\mu)$.  However, at a fixed scattering radius $R_s$, this probability is equivalent to the probability that the neutrino experiences a geometrical time delay between $\tau$ and $\tau + d\tau$, due to the one-to-one correspondence between the scattering angle and time delay.  Thus, using the geometric time delay relation, we obtain the same probability we obtained in Eq.~(\ref{eq:angleprob}), now distributed over a different interval width given by,
\begin{equation}
\label{eq:geotimeprob}
    p_\tau(\tau|R_s)=
\frac{c}{R_sI_0(y)}
\left(2-\frac{c\tau}{R_s}\right)
e^{-yc\tau/R_s}.
\end{equation}
Here  the angular integral $I_n(y)=\int_0^2u^n(2-u)e^{-yu}du$ where $u=1-\mu^{\prime}$. 
If the neutrinos are emitted at a constant rate $\dot N_0$ then the rate of neutrino emission is given by,
\begin{equation}
    dN_{\mathrm{em}}=\dot N_0\,dt_{\mathrm{em}}.
\end{equation}
From Eq.~\eqref{eq:geotimeprob} we know the probability that a scattered neutrino experience a time delay within the interval $\tau$ and $(\tau + d\tau)$. As discussed in the previous section if these neutrinos arrive at the detector at a time $t$ then $t= t_{\rm em}+ \tau$ i.e., the geometrical delay causing the arrival time to be $t$ is $\tau$.
Therefore the number of neutrinos arriving at the detector in the time interval width $dt$ from the emission interval $dt_{\rm em}$ is,
\begin{equation}
\label{eq:diffnunum}
d^2N=
\dot N_0 \,dt_{\mathrm{em}}\,
p_\tau(\tau|R_s)\,dt. 
\end{equation}
Even if the neutrinos are emitted at different times they could in principle have the same arrival time depending on the geometric delay experienced by them. Therefore, it is essential to integrate the above expression over all possible emission times. Thus,
\begin{equation}
\label{eq:rate}
\frac{dN}{dt}\bigg|_{R_s}=\int_{-\infty}^{0}\dot N_0\,
p_\tau(t-t_{\mathrm{em}}|R_s)\,dt_{\mathrm{em}}.
\end{equation}
Here we take the lower limit to be $(-\infty)$ for convenience, which means that the neutrino emission occurs long before black hole formation.
The expression for the neutrino echo arrival rate is therefore,
\begin{equation}
\label{eq:echorate}
\frac{dN_{\rm echo}}{dt}\bigg|_{R_s}=\dot N_0\int_t^{2R_s/c}p_\tau(\tau|R_s)\,d\tau.
\end{equation}
Finally, the normalized arrival time probability distribution $p(t|R_s)=
\frac{1}{N_{\mathrm{echo}}}
\frac{dN_{\mathrm{echo}}}{dt}$ is,
\begin{equation}
\label{eq:angarrtimeprob}
    p(t|R_s)=
\frac{c}{R_sI_1(y)}
\int_{ct/R_s}^{2}(2-u)e^{-yu}du.
\end{equation}
This in the limit $F(q)\rightarrow1$ where we treat the nuclei as point like, becomes $p(t|R_s)= 3c/2R_s\left(1-\frac{ct}{2R_s}\right)^2$. For instance, a thin shell located at $R_s=1000\,\mathrm{km}$ results in a mean arrival time of approximately $1.67\,\mathrm{ms}$ and a maximum arrival time of $6.67\,\mathrm{ms}$ after the termination of the primary neutrino signal.
Thus, even in the absence of any radial spread of the scattering matter, the neutrino echo exhibits a finite temporal width.

\subsection{Case 2: Extended Shell}
\label{subsec:shell}
So far we discussed the angular contribution on the neutrino geometrical delay. There we assumed neutrinos scattering off at a fixed radius. Now we discuss the contribution of a radially extended scattering shell on the arrival time of the neutrino echo events. The radial boundaries are given by $R_{\rm min} \leq R \leq R_{\rm max}$.
The normalized probability density function of the scattering radii of the echo neutrinos is given by,
\begin{equation}
\label{eq:radprobfn}
    P_R(R)=
\frac{R\rho(R)}
{\displaystyle\int_{R_{\min}}^{R_{\max}}
R^{\prime}\rho(R^{\prime})\,dR^{\prime}}.
\end{equation}
Here $\rho(R)$ is the density profile we previously discussed.
The normalized arrival time probability density distribution for this extended shell, $p_{\mathrm{ext}}(t)=\int_{R_{\min}}^{R_{\max}}P_R(R)p(t|R)dR$ would thus be,
\begin{equation}
\label{radarrtimeprob}
p_{\mathrm{ext}}(t)=
\frac{c}
{I_1(y)\displaystyle\int_{R_{\min}}^{R_{\max}}
R'\rho(R')dR'}
\int_{R_{\mathrm{low}}(t)}^{R_{\max}}
\rho(R)
\left[\int_{ct/R}^{2}(2-u)e^{-yu}du\right]dR.
\end{equation}
Here the lower integration limit is $R_{\mathrm{low}}(t)=\max\{R_{\min},ct/2\}$. This is because as discussed earlier the maximum geometrical time delay for a neutrino is $2R/c$ if it scatters at $R$ and thus only radii satisfying $R \geq ct/2$ could contribute to the neutrino echo event at $t$. 

\subsection{The Observable}
\label{subsec:Q}
In the previous sections we discussed the contribution of only angular broadening from a thin shell and then from the radially extended shell towards the neutrino echo arrival time separately. Now we introduce a dimensionless arrival time observable $Q$, which would resolve the degeneracy between the angular and radial broadening scenarios. We compute the statistical moments of the post BH formation neutrino arrival times to define $Q$. 
In general, 
\begin{equation}
\label{eq:genmom}
    \langle t^n \rangle = \int_0^\infty t^n p(t)\,dt,
\end{equation}
 and temporal variance is defined as $\sigma_t^2=\langle t^2\rangle-\langle t\rangle^2.$ Thus, the observable that we introduce is 
\begin{equation}
\label{eq:genq}
Q\equiv\frac{\langle t^2\rangle}{\langle t\rangle^2}=1+\frac{\sigma_t^2}{\langle t\rangle^2}.
\end{equation}
Now, using the probability distribution of arrival time obtained for the thin shell in Eq.~\eqref{eq:angarrtimeprob} and the form of the integral $I_n(y)$ we obtain,
\begin{equation}
\label{eq:genthinmom}
\langle t^n\rangle_{\mathrm{thin}}
=\left(\frac{R_s}{c}\right)^n
\frac{I_{n+1}(y)}{(n+1)I_1(y)}.
\end{equation}
Therefore,
\begin{equation}
\label{eq:thint}
\langle t\rangle_{\mathrm{thin}}
=\frac{R_s}{2c}\frac{I_2(y)}{I_1(y)},
\end{equation}
and
\begin{equation}
\label{eq:thintsq}
\langle t^2\rangle_{\mathrm{thin}}
=\frac{R_s^2}{3c^2}\frac{I_3(y)}{I_1(y)}.
\end{equation}
Therefore, the observable $Q$ for the thin shell scenario would be,
\begin{equation}
\label{eq:qthin}
Q_{\mathrm{thin}}(y)=
\frac{4}{3}
\frac{I_1(y)I_3(y)}{I_2^2(y)}.
\end{equation}
Here we note that $Q_{\rm thin}$ does not depend on the scattering radius and instead depends on the neutrino energy and the nuclear composition through $y$. Thus this independence from the scattering radii gives a characteristic reference value of $Q$ for purely angular broadening scenarios.
Now we compute $Q$ for the radially extended shell. The radial moment is defined by,
\begin{equation}
\label{eq:radmom}
\langle R^n \rangle = \int_{R_{\rm min}}^{R_{\rm max}} R^n P_{R}(R)\, dR.
\end{equation}
Therefore,
\begin{equation}
\label{eq:gentmom}
\langle t^n\rangle_{\mathrm{ext}}
=\frac{\langle R^n\rangle}{c^n}
\frac{I_{n+1}(y)}{(n+1)I_1(y)}.
\end{equation}
Hence the expectation of the arrival time and the square of it for the radially extended scenario are given by,
\begin{equation}
\label{eq:radt}
\langle t\rangle_{\mathrm{ext}}
=\frac{\langle R\rangle}{2c}
\frac{I_2(y)}{I_1(y)},
\end{equation}
and
\begin{equation}
\label{eq:radtsq}
\langle t^2\rangle_{\mathrm{ext}}
=\frac{\langle R^2\rangle}{3c^2}
\frac{I_3(y)}{I_1(y)}.
\end{equation}
Thus the observable $Q$ is,
\begin{equation}
\label{eq:extQ}
Q_{\mathrm{ext}}=
\frac43\frac{I_1(y)I_3(y)}{I_2^2(y)}
\frac{\langle R^2\rangle}{\langle R\rangle^2}.
\end{equation}
The radial variance is given by $\sigma_R^2=\langle R^2\rangle-\langle R\rangle^2$. Using this and the definition of $Q_{\rm thin}$ from Eq.~(\ref{eq:qthin}) we get,
\begin{equation}
\label{eq:Qext}
Q_{\mathrm{ext}}=Q_{\rm thin}\left(1+ \frac{\sigma_R^2}{\langle R \rangle ^2}\right).
\end{equation}
From this expression it is to be noted that we have factorized the angular and radial contributions. While $Q_{\rm thin}$ accounts for
the temporal broadening associated with the angular distribution of the scattered neutrinos for the assumed emission history, the second factor encodes the additional broadening arising from the radial distribution of the scattering matter. In the limiting case of a geometrically thin shell, $\sigma_R^2=0$, we get back $Q_{\mathrm{ext}}=Q_{\rm thin}$.
Two sets of models which assume different density profiles or other parameters can give us the same mean arrival time calculated from the neutrino echo events. Consequently, a measurement of the mean arrival time alone is insufficient to distinguish between such scenarios. However, since $Q$ additionally depends on the second moment of the arrival time distribution, it retains information about the radial spread of the scattering matter. In particular, for a fixed angular distribution, a larger value of $Q$ corresponds to a larger fractional radial spread. Furthermore, rearranging Eq.~(\ref{eq:Qext}), we obtain, $\sigma_R/\langle R\rangle= \sqrt{(Q_{\mathrm{ext}}/Q_{\rm thin})-1}$.
Thus, a measurement of $Q$, together with the theoretically calculated value of $Q_{\rm thin}$, allows us to estimate the fractional radial spread of the scattering matter without assuming a specific functional form for its radial density profile. Combining this with the mean arrival time, the absolute radial spread can be obtained as,
\begin{equation}
\sigma_R= 2c\langle t\rangle \frac{I_1(y)}{I_2(y)}
\sqrt{\frac{Q_{\mathrm{ext}}}{Q_{\rm thin}}-1}.
\end{equation}
Thus we can note that for a given value of $Q$ and a fixed angular distribution, the absolute radial spread increases linearly with the mean arrival time of the neutrino echo events.

\section{Methodology and Results}
\label{sec:results}
In the previous section we introduced the statistical observable $Q$ which facilitates addressing the main objective of our work. However, from \cite{Gullin:2021hfv} it is understood that the number of echo events expected from a failed supernova at the detectors are small. Thus the statistical viability of correctly distinguishing the radial and angular broadening would be low. 

In order to resolve this issue we perform Monte Carlo (MC) simulations under two competing hypotheses. Our null hypothesis is the scattering of the neutrino from the thin shell whereas the second hypothesis is the scattering from a radially extended environment. We perform mock experiments for number events 10 and 36. This is taken from the event yield estimated by \cite{Gullin:2021hfv} at DUNE and Hyper-Kamiokande from a failed SN at a distance of 10kpc.
We consider a coherent scattering of the neutrino from the iron $(A=56)$ nuclei. In order to make our calculations easier we have assumed that our accretion matter is entirely composed of iron \cite{Gullin:2021hfv}. We have included the form factor corrections and have taken the benchmark neutrino energy value to be 50 MeV. We also fix $R_{\rm max}$ at $r_1=5000 \, \rm{km}$.
For each of the MC realizations, a normalized second moment of the arrival time, $\widehat{Q}=\frac{N\sum_{i=1}^{N}t_i^2}
{\left(\sum_{i=1}^{N}t_i\right)^2}$ is computed. Here $t_i$ denotes the arrival time of the $i$-th neutrino event. We perform a one-sided hypothesis test at a significance level of $5\%$. We then determine a critical value of $Q$ below which $95\%$ of the $Q$ values lie. We reject the thin-shell hypothesis whenever $\widehat{Q}>Q_{\rm crit}$. The rejection probability is given as,
\begin{equation}
    P_{\rm rejection}=\frac{1}{N_{\rm MC}}
\sum_{j=1}^{N_{\rm MC}}
\Theta\left(\widehat{Q}_j-Q_{\rm crit}\right),
\end{equation}
where $N_{\rm MC}$ is the total number of Monte Carlo realizations.
Now we present the results of our Monte Carlo simulations.
\begin{figure}[t]
\centering
\begin{minipage}{0.48\textwidth}
\centering
\includegraphics[width=\linewidth,height=25cm,keepaspectratio]{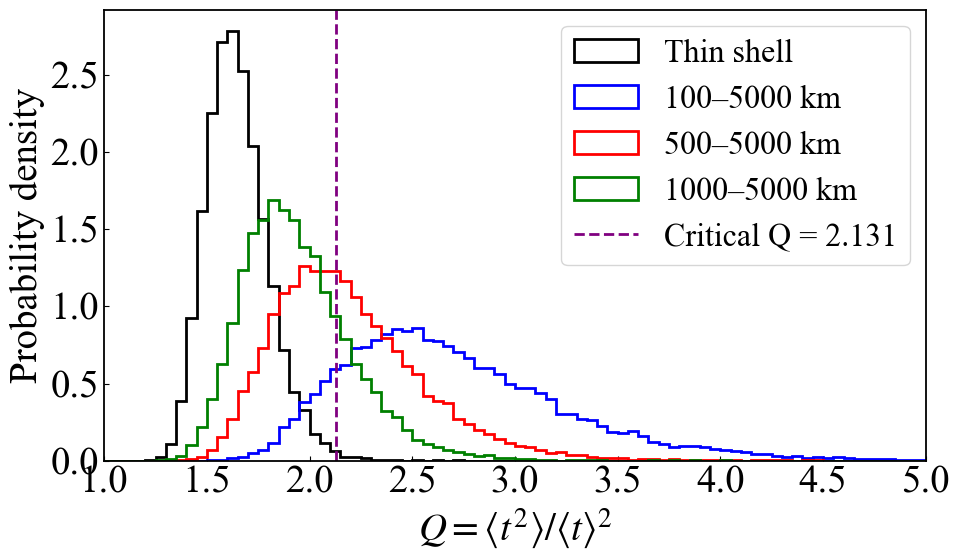}
\end{minipage}
\hfill
\begin{minipage}{0.48\textwidth}
\centering
\includegraphics[width=\linewidth,height=25cm,keepaspectratio]{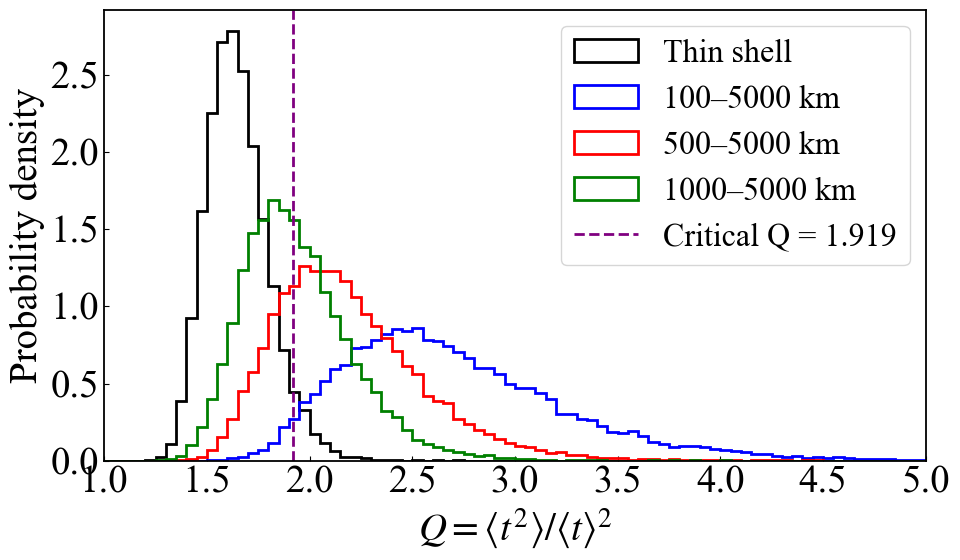}
\end{minipage}
\caption{\textbf{Left:} $Q$ vs probability density plot for $N=10$. 
\textbf{Right:} $Q$ vs probability density plot for $N=36$.}
\label{fig:Q_comparison}
\end{figure}
Fig.~\ref{fig:Q_comparison} shows the probability density distributions of  $Q=\langle t^2\rangle/\langle t\rangle^2$ for the thin shell and for different radial distributions of the scattering material, with $N=10$ (left panel) and $N=36$ (right panel) neutrino events. The black, blue, red, and green curves correspond to the thin-shell, $100$-$5000$ km, $500$-$5000$ km, and $1000$-$5000$ km benchmarks, respectively. The purple dashed lines indicate the critical thresholds obtained from independent thin-shell calibrations, $Q_{\rm crit}=2.131$ for $N=10$ and $Q_{\rm crit}=1.919$ for $N=36$. We see that for the $N=10$ case there are large statistical fluctuations in $\widehat{Q}$ which in turn leads to an overlap between the thin shell and extended shell distributions. This leads to a reduced sensitivity to radial broadening.

Fig.~\ref{fig:Q_comparison} shows the rejection probability in the $R_{\rm min}$-$\gamma$ parameter space where $\gamma$ is the power law index of the density profile.  We used a density profile proportional to $r^{-3/2}$ taken from \cite{Gullin:2021hfv}. Even though this is characteristic of a steady, spherically symmetric free-falling matter, deviations from this behaviour can arise depending on the progenitor structure and the hydrodynamical evolution of the collapsing star. Numerical simulations of massive stellar collapse have found post-collapse density profiles with power-law indices ranging from approximately $1.36$ to $1.55$ \cite{Halevi:2022uso}. Furthermore, studies of neutrino scattering in core-collapse supernova environments have considered both shallower and steeper density profiles \cite{Sarikas:2012vb,Cherry:2012zw}. Even in Ref.~\cite{Gullin:2021hfv}, it is mentioned that shock revival prior to black hole formation can lead to departures from the canonical free-fall density profile. Thus we vary the power-law index over the range $1\leq\gamma\leq3$ to investigate the sensitivity of our proposed observable on the density profile. For the $N=10$ (left panel) case, the rejection probability of greater than $50\%$ is seen only in a very restricted region of small $R_{\rm min}$ which corresponds to a comparatively extended shell. On the other hand, a rejection probability of $90\%$ is seen in the $N=36$ (right panel) case. As $R_{\min}$ approaches $R_{\max}$, the radial distribution becomes increasingly narrow, reducing its distinguishability from the thin-shell hypothesis.
\begin{figure}[t]
\centering
\begin{minipage}{0.50\textwidth}
\centering
\includegraphics[width=\linewidth,height=18cm,keepaspectratio]{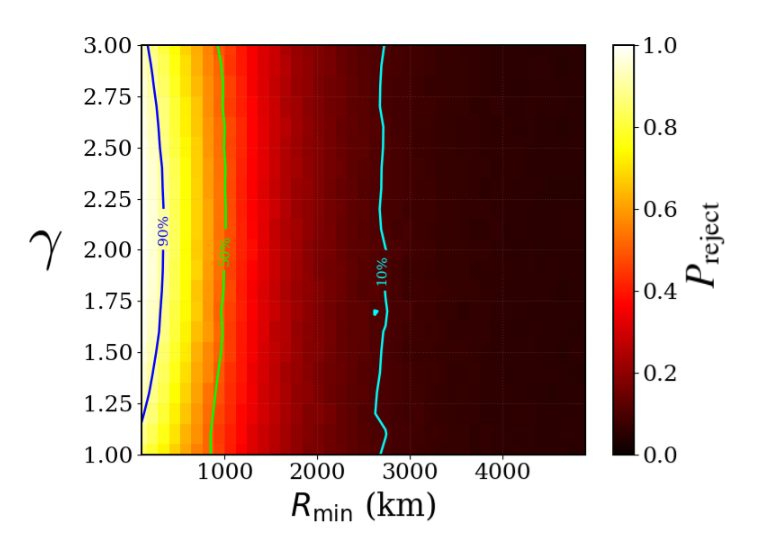}
\end{minipage}
\hfill
\begin{minipage}{0.46\textwidth}
\centering
\includegraphics[width=\linewidth,height=18cm,keepaspectratio]{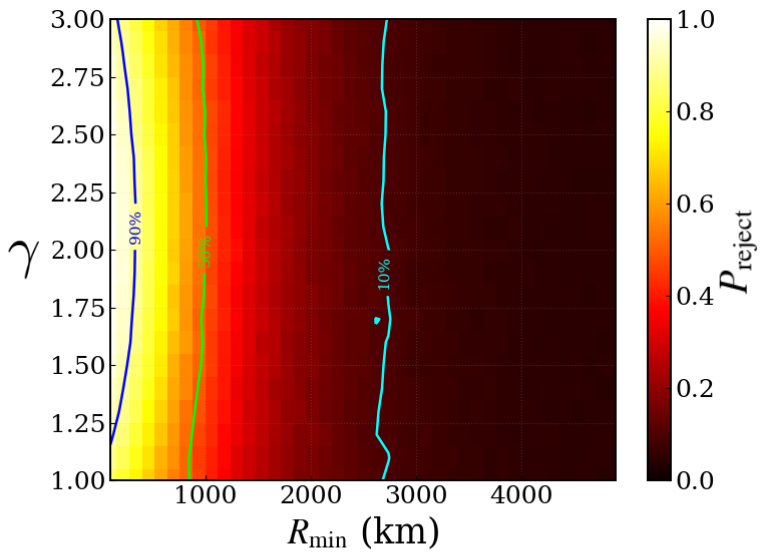}
\end{minipage}
\caption{\textbf{Left:} $Q$ vs probability density plot for $N=36$. 
\textbf{Right:} $Q$ vs probability density plot for $N=10$.}
\label{fig:Q_comparison}
\end{figure}
%
%
\begin{figure}[h!]
    \centering
    \includegraphics[width=0.6\textwidth]{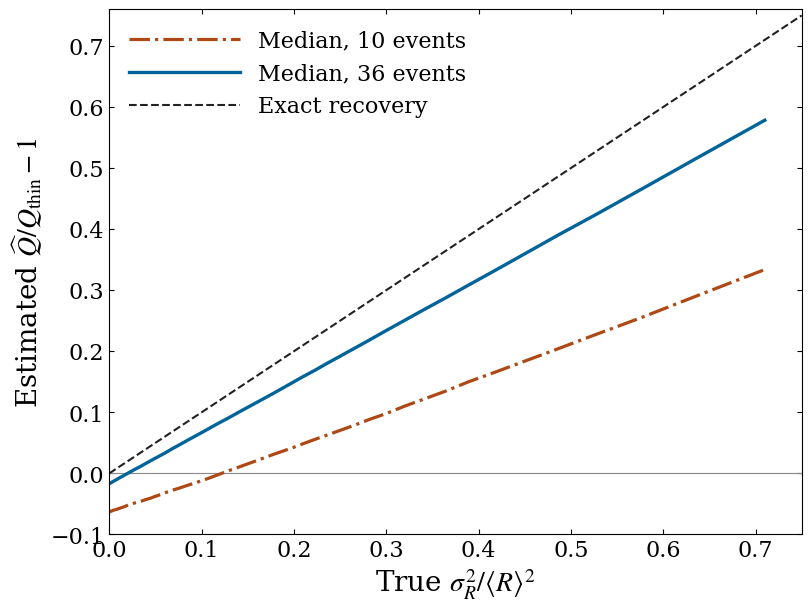}
    \caption{Median reconstructed fractional radiance $\widehat{Q}/Q_{\rm thin}-1$ vs its true value $\sigma_R^2/\langle R\rangle^2$ for 10 and 36 neutrino events.}
    \label{fractional_variance}
\end{figure}

In Fig.~\ref{fractional_variance} we check the ability of $Q$ to reconstruct the analytically calculated fractional radial variance of the scattering matter. It shows the median reconstructed fractional radial variance, $\widehat{Q}/Q_{\rm thin}-1$ as a function of its true value $\sigma_R^2/\langle r \rangle^2$ for $N=10$ and $N=36$ neutrino echo events. The black dashed line is the exact reconstruction. We see that there is a monotonic increase in the reconstructed fractional radial variance with respect to its true value for both event samples. However, the reconstruction becomes better with increasing event statistics. This result shows the potential of neutrino echo arrival times to quantitatively probe the radial extent of the scattering matter.

\section{Conclusion}
\label{sec:conclusion}
In this work we explored the possibility of using neutrino echoes to probe the radial distribution of accreting matter surrounding a PNS before its collapse into a black hole. Since both the scattering angle and radius contribute to the temporal broadening of the echo, disentangling their contributions is important in achieving the above mentioned goal. In order to resolve this, we introduced a dimensionless observable $Q$ which quantifies the spread of the echo. Using Monte Carlo simulations we examined the ability of $Q$ to distinguish between the scenarios which led to the degeneracy.
Note that our analysis assumes an accretion flow composed entirely of iron nuclei, with neutrinos undergoing a single coherent elastic scattering. We also assume a constant neutrino emission which is followed by an instantaneous cutoff at BH formation. We also considered monochromatic neutrinos while computing the nuclear form factors.
The capability to determine radial broadening could provide more information about the spatial distribution of the scattering matter. In a failed SN, if there is some amount of shock revival prior to BH formation it could modify the surrounding matter distribution which in turn could modify the temporal structure of the neutrino echo. Therefore, our proposed observable with additional modelling could be a complementary probe of the accretion environment.

We would like to extend this analysis including neutrino energy spectra, hydrodynamical simulations and detector response functions in our future work.

\acknowledgments{UKD acknowledges support from the Anusandhan National Research Foundation (ANRF), Government of India under Grant Reference No.~CRG/2023/003769. AJ thanks the DST-INSPIRE for support through the INSPIRE fellowship. BD and AJ thank Shamik Niyogi for useful discussions.}


\bibliographystyle{JHEP}
\bibliography{echo.bib}

\providecommand{\href}[2]{#2}\begingroup\raggedright\begin{thebibliography}{10}

\bibitem{Bethe:1985sox}
H.A.~Bethe and J.R.~Wilson, \emph{{Revival of a stalled supernova shock by
  neutrino heating}}, \href{https://doi.org/10.1086/163343}{\emph{Astrophys.
  J.} {\bfseries 295} (1985) 14}.

\bibitem{Janka:1996tu}
H.T.~Janka and E.~Mueller, \emph{{Neutrino heating, convection, and the
  mechanism of Type-II supernova explosions.}}, {\emph{Astron. Astrophys.}
  {\bfseries 306} (1996) 167}.

\bibitem{Burrows:2020qrp}
A.~Burrows and D.~Vartanyan, \emph{{Core-Collapse Supernova Explosion Theory}},
  \href{https://doi.org/10.1038/s41586-020-03059-w}{\emph{Nature} {\bfseries
  589} (2021) 29} [\href{https://arxiv.org/abs/2009.14157}{{\ttfamily
  2009.14157}}].

\bibitem{Bollig:2020phc}
R.~Bollig, N.~Yadav, D.~Kresse, H.T.~Janka, B.~M{\"u}ller and A.~Heger,
  \emph{{Self-consistent 3D Supernova Models From {\ensuremath{-}}7 Minutes to
  +7 s: A 1-bethe Explosion of a {\ensuremath{\sim}}19 $M_\odot$ Progenitor}},
  \href{https://doi.org/10.3847/1538-4357/abf82e}{\emph{Astrophys. J.}
  {\bfseries 915} (2021) 28}
  [\href{https://arxiv.org/abs/2010.10506}{{\ttfamily 2010.10506}}].

\bibitem{Boccioli:2025uca}
L.~Boccioli, D.~Vartanyan, E.P.~O'Connor and D.~Kasen, \emph{{Neutrino heating
  in 1D, 2D, and 3D core-collapse supernovae: characterizing the explosion of
  high-compactness stars}},
  \href{https://doi.org/10.1093/mnras/staf963}{\emph{Mon. Not. Roy. Astron.
  Soc.} {\bfseries 540} (2025) 3885}
  [\href{https://arxiv.org/abs/2501.06784}{{\ttfamily 2501.06784}}].

\bibitem{Maltsev:2025bgs}
K.~Maltsev, F.R.N.~Schneider, I.~Mandel, B.~Mueller, A.~Heger, F.K.~Roepke
  et~al., \emph{{Explodability criteria for the neutrino-driven supernova
  mechanism}}, \href{https://doi.org/10.1051/0004-6361/202554931}{\emph{Astron.
  Astrophys.} {\bfseries 700} (2025) A20}
  [\href{https://arxiv.org/abs/2503.23856}{{\ttfamily 2503.23856}}].

\bibitem{Neustadt:2021jjt}
J.M.M.~Neustadt, C.S.~Kochanek, K.Z.~Stanek, C.M.~Basinger, T.~Jayasinghe,
  C.T.~Garling et~al., \emph{{The search for failed supernovae with the Large
  Binocular Telescope: a new candidate and the failed SN fraction with 11~yr of
  data}}, \href{https://doi.org/10.1093/mnras/stab2605}{\emph{Mon. Not. Roy.
  Astron. Soc.} {\bfseries 508} (2021) 516}
  [\href{https://arxiv.org/abs/2104.03318}{{\ttfamily 2104.03318}}].

\bibitem{Chan:2017tdg}
C.~Chan, B.~M{\"u}ller, A.~Heger, R.~Pakmor and V.~Springel, \emph{{Black hole
  formation and fallback during the supernova explosion of a $40
  \,\mathrm{M}_\odot$ star}},
  \href{https://doi.org/10.3847/2041-8213/aaa28c}{\emph{Astrophys. J. Lett.}
  {\bfseries 852} (2018) L19}
  [\href{https://arxiv.org/abs/1710.00838}{{\ttfamily 1710.00838}}].

\bibitem{Sumiyoshi:2006id}
K.~Sumiyoshi, S.~Yamada, H.~Suzuki and S.~Chiba, \emph{{Neutrino signals from
  the formation of black hole: A probe of equation of state of dense matter}},
  \href{https://doi.org/10.1103/PhysRevLett.97.091101}{\emph{Phys. Rev. Lett.}
  {\bfseries 97} (2006) 091101}
  [\href{https://arxiv.org/abs/astro-ph/0608509}{{\ttfamily
  astro-ph/0608509}}].

\bibitem{Sumiyoshi:2007pp}
K.~Sumiyoshi, S.~Yamada and H.~Suzuki, \emph{{Dynamics and neutrino signal of
  black hole formation in non-rotating failed supernovae. 1. EOS dependence}},
  \href{https://doi.org/10.1086/520876}{\emph{Astrophys. J.} {\bfseries 667}
  (2007) 382} [\href{https://arxiv.org/abs/0706.3762}{{\ttfamily 0706.3762}}].

\bibitem{Sumiyoshi:2008zw}
K.~Sumiyoshi, S.~Yamada and H.~Suzuki, \emph{{Dynamics and neutrino signal of
  black hole formation in non-rotating failed supernovae. II. progenitor
  dependence}}, \href{https://doi.org/10.1086/592183}{\emph{Astrophys. J.}
  {\bfseries 688} (2008) 1176}
  [\href{https://arxiv.org/abs/0808.0384}{{\ttfamily 0808.0384}}].

\bibitem{Fischer:2008rh}
T.~Fischer, S.C.~Whitehouse, A.~Mezzacappa, F.K.~Thielemann and
  M.~Liebendorfer, \emph{{The neutrino signal from protoneutron star accretion
  and black hole formation}},
  \href{https://doi.org/10.1051/0004-6361/200811055}{\emph{Astron. Astrophys.}
  {\bfseries 499} (2009) 1} [\href{https://arxiv.org/abs/0809.5129}{{\ttfamily
  0809.5129}}].

\bibitem{OConnor:2010moj}
E.~O'Connor and C.D.~Ott, \emph{{Black Hole Formation in Failing Core-Collapse
  Supernovae}},
  \href{https://doi.org/10.1088/0004-637X/730/2/70}{\emph{Astrophys. J.}
  {\bfseries 730} (2011) 70} [\href{https://arxiv.org/abs/1010.5550}{{\ttfamily
  1010.5550}}].

\bibitem{daSilvaSchneider:2020ddu}
A.~da~Silva~Schneider, E.~O'Connor, E.~Granqvist, A.~Betranhandy and
  S.M.~Couch, \emph{{Equation of State and Progenitor Dependence of
  Stellar-mass Black Hole Formation}},
  \href{https://doi.org/10.3847/1538-4357/ab8308}{\emph{Astrophys. J.}
  {\bfseries 894} (2020) 4} [\href{https://arxiv.org/abs/2001.10434}{{\ttfamily
  2001.10434}}].

\bibitem{Burrows:2024wqv}
A.~Burrows, T.~Wang and D.~Vartanyan, \emph{{Channels of Stellar-mass Black
  Hole Formation}},  \href{https://arxiv.org/abs/2412.07831}{{\ttfamily
  2412.07831}}.

\bibitem{Maltsev:2026woo}
K.~Maltsev, \emph{{Black hole formation from failed supernovae: theory and
  observations}},  \href{https://arxiv.org/abs/2612.02774}{{\ttfamily
  2612.02774}}.

\bibitem{bodenheimer_woosley_1983}
P.~Bodenheimer and S.~Woosley, \emph{Two-dimensional supernova model with
  rotation and nuclear burning}, {\emph{Astrophys. J.} {\bfseries 269} (1983)
  281–291}.

\bibitem{Woosley:1993wj}
S.E.~Woosley, \emph{{Gamma-ray bursts from stellar mass accretion disks around
  black holes}}, \href{https://doi.org/10.1086/172359}{\emph{Astrophys. J.}
  {\bfseries 405} (1993) 273}.

\bibitem{MacFadyen:1998vz}
A.~MacFadyen and S.E.~Woosley, \emph{{Collapsars: Gamma-ray bursts and
  explosions in 'failed supernovae'}},
  \href{https://doi.org/10.1086/307790}{\emph{Astrophys. J.} {\bfseries 524}
  (1999) 262} [\href{https://arxiv.org/abs/astro-ph/9810274}{{\ttfamily
  astro-ph/9810274}}].

\bibitem{Kochanek:2008mp}
C.S.~Kochanek, J.F.~Beacom, M.D.~Kistler, J.L.~Prieto, K.Z.~Stanek,
  T.A.~Thompson et~al., \emph{{A Survey About Nothing: Monitoring a Million
  Supergiants for Failed Supernovae}},
  \href{https://doi.org/10.1086/590053}{\emph{Astrophys. J.} {\bfseries 684}
  (2008) 1336} [\href{https://arxiv.org/abs/0802.0456}{{\ttfamily 0802.0456}}].

\bibitem{Janka:2012wk}
H.-T.~Janka, \emph{{Explosion Mechanisms of Core-Collapse Supernovae}},
  \href{https://doi.org/10.1146/annurev-nucl-102711-094901}{\emph{Ann. Rev.
  Nucl. Part. Sci.} {\bfseries 62} (2012) 407}
  [\href{https://arxiv.org/abs/1206.2503}{{\ttfamily 1206.2503}}].

\bibitem{Gerke_2015}
J.R.~Gerke, C.S.~Kochanek and K.Z.~Stanek, \emph{The search for failed
  supernovae with the large binocular telescope: first candidates},
  \href{https://doi.org/10.1093/mnras/stv776}{\emph{Monthly Notices of the
  Royal Astronomical Society} {\bfseries 450} (2015) 3289–3305}.

\bibitem{Gullin:2021hfv}
S.~Gullin, E.P.~O{\textquoteright}Connor, J.-S.~Wang and J.~Tseng,
  \emph{{Neutrino Echos following Black Hole Formation in Core-collapse
  Supernovae}},
  \href{https://doi.org/10.3847/1538-4357/ac4420}{\emph{Astrophys. J.}
  {\bfseries 926} (2022) 212}
  [\href{https://arxiv.org/abs/2109.13242}{{\ttfamily 2109.13242}}].

\bibitem{Beacom:2000qy}
J.F.~Beacom, R.N.~Boyd and A.~Mezzacappa, \emph{{Black Hole Formation in Core
  Collapse Supernovae and Time-of-Flight Measurements of the Neutrino Masses}},
  \href{https://doi.org/10.1103/PhysRevD.63.073011}{\emph{Phys. Rev. D}
  {\bfseries 63} (2001) 073011}
  [\href{https://arxiv.org/abs/astro-ph/0010398}{{\ttfamily
  astro-ph/0010398}}].

\bibitem{Baumgarte:1996iu}
T.W.~Baumgarte, S.A.~Teukolsky, S.L.~Shapiro, H.T.~Janka and W.~Keil,
  \emph{{Delayed collapse of hot neutron stars to black holes via hadronic
  phase transitions}}, \href{https://doi.org/10.1086/177738}{\emph{Astrophys.
  J.} {\bfseries 468} (1996) 823}.

\bibitem{Li:2020ujl}
S.W.~Li, L.F.~Roberts and J.F.~Beacom, \emph{{Exciting Prospects for Detecting
  Late-Time Neutrinos from Core-Collapse Supernovae}},
  \href{https://doi.org/10.1103/PhysRevD.103.023016}{\emph{Phys. Rev. D}
  {\bfseries 103} (2021) 023016}
  [\href{https://arxiv.org/abs/2008.04340}{{\ttfamily 2008.04340}}].

\bibitem{Pan:2017tpk}
K.-C.~Pan, M.~Liebend{\"o}rfer, S.M.~Couch and F.-K.~Thielemann,
  \emph{{Equation of State Dependent Dynamics and Multi-messenger Signals from
  Stellar-mass Black Hole Formation}},
  \href{https://doi.org/10.3847/1538-4357/aab71d}{\emph{Astrophys. J.}
  {\bfseries 857} (2018) 13}
  [\href{https://arxiv.org/abs/1710.01690}{{\ttfamily 1710.01690}}].

\bibitem{Kuroda:2018gqq}
T.~Kuroda, K.~Kotake, T.~Takiwaki and F.-K.~Thielemann, \emph{{A full general
  relativistic neutrino radiation-hydrodynamics simulation of a collapsing very
  massive star and the formation of a black hole}},
  \href{https://doi.org/10.1093/mnrasl/sly059}{\emph{Mon. Not. Roy. Astron.
  Soc.} {\bfseries 477} (2018) L80}
  [\href{https://arxiv.org/abs/1801.01293}{{\ttfamily 1801.01293}}].

\bibitem{Walk:2019miz}
L.~Walk, I.~Tamborra, H.-T.~Janka, A.~Summa and D.~Kresse, \emph{{Neutrino
  emission characteristics of black hole formation in three-dimensional
  simulations of stellar collapse}},
  \href{https://doi.org/10.1103/PhysRevD.101.123013}{\emph{Phys. Rev. D}
  {\bfseries 101} (2020) 123013}
  [\href{https://arxiv.org/abs/1910.12971}{{\ttfamily 1910.12971}}].

\bibitem{Pan:2020idl}
K.-C.~Pan, M.~Liebend{\"o}rfer, S.M.~Couch and F.-K.~Thielemann, \emph{{Stellar
  Mass Black Hole Formation and Multimessenger Signals from Three-dimensional
  Rotating Core-collapse Supernova Simulations}},
  \href{https://doi.org/10.3847/1538-4357/abfb05}{\emph{Astrophys. J.}
  {\bfseries 914} (2021) 140}
  [\href{https://arxiv.org/abs/2010.02453}{{\ttfamily 2010.02453}}].

\bibitem{Rahman:2021dvs}
N.~Rahman, H.-T.~Janka, G.~Stockinger and S.~Woosley, \emph{{Pulsational
  pair-instability supernovae: gravitational collapse, black hole formation,
  and beyond}}, \href{https://doi.org/10.1093/mnras/stac758}{\emph{Mon. Not.
  Roy. Astron. Soc.} {\bfseries 512} (2022) 4503}
  [\href{https://arxiv.org/abs/2112.09707}{{\ttfamily 2112.09707}}].

\bibitem{Kuroda:2023mzi}
T.~Kuroda and M.~Shibata, \emph{{Failed supernova simulations beyond black hole
  formation}}, \href{https://doi.org/10.1093/mnras/stad2710}{\emph{Mon. Not.
  Roy. Astron. Soc.} {\bfseries 526} (2023) 152}
  [\href{https://arxiv.org/abs/2307.06192}{{\ttfamily 2307.06192}}].

\bibitem{Halevi:2025mga}
G.~Halevi, S.~Shankar, P.~M{\"o}sta, R.~Haas and E.~Schnetter, \emph{{A Black
  Hole Is Born: 3D General-relativistic Magnetohydrodynamic Simulation of Black
  Hole Formation from Core Collapse}},
  \href{https://doi.org/10.3847/2041-8213/ae08a6}{\emph{Astrophys. J. Lett.}
  {\bfseries 991} (2025) L51}
  [\href{https://arxiv.org/abs/2506.20837}{{\ttfamily 2506.20837}}].

\bibitem{Freedman:1973yd}
D.Z.~Freedman, \emph{{Coherent Neutrino Nucleus Scattering as a Probe of the
  Weak Neutral Current}},
  \href{https://doi.org/10.1103/PhysRevD.9.1389}{\emph{Phys. Rev. D} {\bfseries
  9} (1974) 1389}.

\bibitem{Drukier:1984vhf}
A.~Drukier and L.~Stodolsky, \emph{{Principles and Applications of a Neutral
  Current Detector for Neutrino Physics and Astronomy}},
  \href{https://doi.org/10.1103/PhysRevD.30.2295}{\emph{Phys. Rev. D}
  {\bfseries 30} (1984) 2295}.

\bibitem{Horowitz:2003cz}
C.J.~Horowitz, K.J.~Coakley and D.N.~McKinsey, \emph{{Supernova observation via
  neutrino - nucleus elastic scattering in the CLEAN detector}},
  \href{https://doi.org/10.1103/PhysRevD.68.023005}{\emph{Phys. Rev. D}
  {\bfseries 68} (2003) 023005}
  [\href{https://arxiv.org/abs/astro-ph/0302071}{{\ttfamily
  astro-ph/0302071}}].

\bibitem{Burrows:2004vq}
A.~Burrows, S.~Reddy and T.A.~Thompson, \emph{{Neutrino opacities in nuclear
  matter}}, \href{https://doi.org/10.1016/j.nuclphysa.2004.06.012}{\emph{Nucl.
  Phys. A} {\bfseries 777} (2006) 356}
  [\href{https://arxiv.org/abs/astro-ph/0404432}{{\ttfamily
  astro-ph/0404432}}].

\bibitem{Biassoni_2012}
M.~Biassoni and C.~Martinez, \emph{Study of supernova -nucleus coherent
  scattering interactions},
  \href{https://doi.org/10.1016/j.astropartphys.2012.05.009}{\emph{Astroparticle
  Physics} {\bfseries 36} (2012) 151–155}.

\bibitem{Papoulias:2013gha}
D.K.~Papoulias and T.S.~Kosmas, \emph{{Nuclear aspects of neutral current
  non-standard $\nu$-nucleus reactions and the role of the exotic $\mu^-\to
  e^{-}$ transitions experimental limits}},
  \href{https://doi.org/10.1016/j.physletb.2013.12.028}{\emph{Phys. Lett. B}
  {\bfseries 728} (2014) 482}
  [\href{https://arxiv.org/abs/1312.2460}{{\ttfamily 1312.2460}}].

\bibitem{Burrows:2002jv}
A.~Burrows and T.A.~Thompson, \emph{{Neutrino - matter interaction rates in
  supernovae: The Essential microphysics of core collapse}},
  \href{https://arxiv.org/abs/astro-ph/0211404}{{\ttfamily astro-ph/0211404}}.

\bibitem{Shima:2025ayj}
T.~Shima, \emph{{Recoil-enabled energy transfer from coherent neutrino
  scattering in core-collapse supernovae}},
  \href{https://doi.org/10.1016/j.physletb.2025.140135}{\emph{Phys. Lett. B}
  {\bfseries 872} (2026) 140135}
  [\href{https://arxiv.org/abs/2511.04896}{{\ttfamily 2511.04896}}].

\bibitem{Halevi:2022uso}
G.~Halevi, B.~Wu, P.~Moesta, O.~Gottlieb, A.~Tchekhovskoy and
  D.R.~Aguilera-Dena, \emph{{Density Profiles of Collapsed Rotating Massive
  Stars Favor Long Gamma-Ray Bursts}},
  \href{https://doi.org/10.3847/2041-8213/acb702}{\emph{Astrophys. J. Lett.}
  {\bfseries 944} (2023) L38}
  [\href{https://arxiv.org/abs/2211.11781}{{\ttfamily 2211.11781}}].

\bibitem{Sarikas:2012vb}
S.~Sarikas, I.~Tamborra, G.~Raffelt, L.~Hudepohl and H.-T.~Janka,
  \emph{{Supernova neutrino halo and the suppression of self-induced flavor
  conversion}}, \href{https://doi.org/10.1103/PhysRevD.85.113007}{\emph{Phys.
  Rev. D} {\bfseries 85} (2012) 113007}
  [\href{https://arxiv.org/abs/1204.0971}{{\ttfamily 1204.0971}}].

\bibitem{Cherry:2012zw}
J.F.~Cherry, J.~Carlson, A.~Friedland, G.M.~Fuller and A.~Vlasenko,
  \emph{{Neutrino scattering and flavor transformation in supernovae}},
  \href{https://doi.org/10.1103/PhysRevLett.108.261104}{\emph{Phys. Rev. Lett.}
  {\bfseries 108} (2012) 261104}
  [\href{https://arxiv.org/abs/1203.1607}{{\ttfamily 1203.1607}}].

\end{thebibliography}\endgroup

\end{document}